# The Role of Production Concentration and Perishability in the Structure of Agricultural Trade Networks in West Africa

Lacey Harris-Coble[*] and Olivier Walther
Department of Geography, University of Florida, Gainesville, Florida, USA
*Corresponding author lharriscoble@ufl.edu

11/18/2026

## Abstract

Agricultural trade networks move agricultural food products between places of production and consumption, and are critical to food security and economic development in West Africa. However, their subnational structure remains poorly understood due to limited data availability and a high level of informal trade. This article uses disaggregated trade data collected from 2010 to 2022 by the Permanent Interstate Committee for Drought Control in the Sahel (CILSS) to characterize and compare five crop trade networks: maize, millet, rice, onion and tomato. Drawing a conceptual framework rooted in economic geography, we hypothesize that crop trade network structures are shaped by two factors: perishability, which limits the distance a crop can travel before spoiling, and spatial concentration in production, which centralizes flows around a small number of markets. We characterize the regional geography of each trade network and compare the crop networks based on measures of centralization and connectivity to examine whether differences in perishability and production concentration can explain observed differences in network structure. As predicted, the maize and millet trade networks had higher modularity and flow redundancy reflecting spatially dispersed production, while the onion trade network was highly centralized due to intensive production in a few specific areas. However, the rice and tomato trade networks shared structural similarities, which could be due to the importance of urban consumption for these crops. The regional scale of agricultural trade networks should encourage West African countries to harmonize their food security policies and shift from a “corridor” to a more networked perspective.

**Key words**
Agricultural trade, network analysis, West Africa, resilience

# 1. Introduction

Agricultural trade networks play a vital role in global trade by facilitating the movement of agricultural products between places of production and consumption (Wang et al., 2023). Because of the interconnectedness of global markets, these networks help meet the growing needs of the world’s population and ensure greater food security in regions suffering from chronic or temporary shortages. Agricultural trade networks also contribute to local economic development by enabling producers to specialize in certain crops for which they have comparative advantages. The COVID-19 pandemic and the conflict in Ukraine have recently highlighted the strategic importance of these networks, as well as their relative vulnerability to various epidemiological or political shocks affecting the global economy (Li et al., 2024; Jafari et al., 2022).

To date, the structure of these agricultural trade networks has primarily been studied at the national level and/or by aggregating multiple products together from a sectoral perspective (see Torreggiani et al., 2018 for an exception). Grouping flows by country and by broad product type simplifies the formal analysis of these networks, though at the cost of a significant loss of detail regarding the structure of economic relationships.

This article aims to fill this gap by leveraging disaggregated data collected by the Permanent Interstate Committee for Drought Control in the Sahel (CILSS) that document both formal and informal trade in West Africa from 2010 to 2022 (Bouët et al., 2021). Building on this unique dataset, our objective is twofold. First, we aim to describe the subnational structure of five crop trade networks that are particularly vital to the West African economy: maize, millet, rice, onions, and tomatoes. This initial descriptive step is necessary given the relative lack of formal network studies on this subject in the region. While previous studies have used CILSS data to study regional trade in West Africa at the national level (OECD, 2025a), our paper is, to our knowledge, the first attempt to examine the geography of agricultural trade for multiple commodities at the subnational level. We argue that this level is the most relevant to understand how specific production regions supply a growing, and increasingly urban, population.

Our second objective is to identify some of the main spatial factors that explain differences between the structures of individual crop trade networks. We hypothesize that the structure of agricultural trade networks is subject to two major constraints: the need to move crops before they spoil, and the degree to which production is concentrated spatially. The first factor reflects how transportation costs shape the locations of agricultural production, while the second one reflects how agglomeration forces lead to the concentration and intensification of agricultural production in certain places. We expect that crops with similar patterns in terms of perishability and intensity of production will have similar network structures. This approach is well suited to capturing the significant heterogeneity of West Africa in terms of production, particularly the agroecological complementarities that exist between different production regions, from the arid Sahel to the Gulf of Guinea (OECD/SWAC, 2014; Harris-Coble et al., 2026).

This paper is structured as follows. We first review the literature on agricultural trade networks. Next, we present a conceptual framework drawing on classic concepts in economic geography and show how these ideas can be tested using network analysis. Third, we apply our conceptual framework to data on agricultural trade networks in West Africa and discuss our results. Finally, we conclude with potential directions for policy.

## 2. Literature review

### *2.1 Global agricultural trade networks*

A growing body of literature has used formal approaches to examine the structure, evolution and resilience of agricultural trade networks. At the global scale, researchers have used bilateral agricultural trade data from the United Nations (UN) and Food and Agriculture Organization (FAO) to study the network structure of individual crops, such as wheat, rice, soybean, corn, coffee and oil palm, a select group of critical crops or product type such as cereals, meat, or seafood, or aggregated agri-food network across all commodities.

Across these diverse studies some common findings emerge. First, agricultural trade networks have small-world and scale-free properties, which means that most nodes can be reached through relatively few connections, and only a few nodes are very well connected (Cao and Lei, 2025; Dupas et al., 2019; Fair et al., 2017; Ma et al., 2025; Qiang et al., 2019; Xiao and Wu, 2026). Second, the distribution of connections and trade flows is heterogenous and highly concentrated in a small number of countries, such as the United States or China, where agriculture is heavily mechanized (Ercsey-Ravasz et al., 2012; Gephart and Pace, 2015; Ji et al., 2024; Dupas et al., 2022). Third, the density of the aggregated trade network has increased over time (Dong et al., 2022; Chen and Zhao, 2023), particularly after the inclusion of China into the World Trade Organization and other rounds of policy negotiations (Jafari et al., 2022).

While a significant number of studies have examined the aggregated agricultural trade network or the trade networks of individual products, only a handful of studies have compared the trade network structures for different types of commodities. Barigozzi et al. (2010) were the first to observe differences in network structures across individual products in the international trade network, noting that observed properties of the overall trade network were the result of the aggregation of very heterogeneous individual commodity networks.

Similarly, Torreggiani et al. (2018) found for the multi-network of agricultural trade that there was substantial heterogeneity across layers representing each product in each year. They find that the layers have assortative connection patterns, also seen in scale-free networks, where highly connected countries tend to import from and export to countries that are themselves highly connected. crops like wheat, cocoa and barley are characterized by networks with high connectivity and centrality, but lower assortativity, while other crops like sorghum and cassava have less connected networks and have more intense trade relationships. In between these two typologies, crops like maize rice and soybeans are less internally connected than wheat but have stronger and more variable reciprocal connections. In a comparison of eight types of aggregated crop and livestock product categories, Qiang et al. (2019) find the density consistently higher over time for the cereal and fruit trade networks and lowest for the root and tuber trade network.

Taken together these studies point towards notable and stable differences in crop trade networks and the need to account for each commodity network’s unique properties when considering food policies.

### *2.2 West African trade networks*

Apart from global databases of official statistics, trade network studies are often limited by the availability of subnational data. These limitations are particularly important in regions such as West Africa, where the prevalence of informal trade leads to significant undercounting in official statistics and data collection efforts are frequently interrupted by lack of funding or political will (Walther et al., 2025; OECD, 2025a).

To overcome these difficulties, studies of agricultural networks have focused on livestock and used veterinary certificates, surveys or CILSS trade data to map livestock movement networks in West Africa. These studies highlight three important characteristics of the livestock trade network in West Africa: the regional scale of livestock trade across borders (Dean et al., 2013; Motta et al., 2017; Ciss et al., 2023), the importance of key hub markets (Valerio et al., 2020; Mesdour et al., 2024), and the reliance on the road network to ship live animals by truck (Apolloni et al., 2018). Furthermore, Valerio et al. (2020) find that both national and cross-border trade groups exist, while Apolloni et al. (2018) observe differences in mobility patterns influenced by animal movements for the religious festivity of Tabaski (Eid al-Adha).

While the livestock trade network has been relatively well studied in West Africa, regional-scale studies of other trade networks have not been conducted to our knowledge. Recent work by OECD (2025a) highlighted the importance of regional trade across many diverse agricultural products as well as the large quantity of informal regional trade. However, that study was conducted at the country-scale rather than at the market-scale, which allows for more in-depth analysis of the network structure across the region. With a changing regional context, understanding the structure and geography of agricultural trade networks at the regional scale can inform policymakers on how to increase connectivity and resilience (Harris-Coble et al., 2026).

## **3. Conceptual framework**

Our conceptual framework is based on the concept of “spatial social networks” developed to study how relative locations in geographic space are related to structural positions in network space (Radil et al., 2010). This perspective comes from the growing engagement of geographers with network science analysis as well as theory (Glückler and Panitz, 2021; Uitermark and Van Meeteren, 2021). Recent work has emphasized the need to explicitly consider the role of geographic space in the formation and maintenance of network connections (Andris and Sarkar, 2022). We expand on this framework by proposing connections between the economic geography of agricultural production and patterns observed in the structure of agricultural products.

Rather than looking for similarities in network structure based on the crop category, we explore if similarities in the economic geography of production and transport may influence the trade network structure. Although there are many potential factors influencing network structure, we focus on how perishability influences the distance that a crop travels and how the intensity of cultivation influences its spatial concentration in production.

Perishability remains a daunting challenge on a continent characterized by sparse and poorly maintained road networks, long distances between markets and various forms of political uncertainty (Arvis et al., 2007; Christ and Ferrantino, 2011; Owino et al., 2025). Agricultural products can be categorized into highly perishable, semi-perishable and non-perishable categories based on their shelf life at ambient temperatures (Goshal, 2018). Tomatoes are a highly perishable commodity due to their high water content, and have a shelf life of approximately 2 weeks when picked green and stored at 12.5 degrees Celsius (Suslow and Cantwell, 1997). Onions are a semi-perishable commodity with a shelf life between 6 and 9 months (Suslow, 1996). Cereal grains are a non-perishable commodity due to their low water content and should not spoil under normal conditions unless they are exposed to moisture or pests (Goshal, 2018).

Research on supply chain design highlights how perishability influences tradeoffs between efficiency and responsiveness. For products that are shelf-stable, cost efficiency is prioritized in supply chain design, while for perishable products whose value degrades over time, responsiveness and efficiency need to be balanced in supply chain design (Blackburn and Scudder, 2009). In a study in Colombia, (Bolívar et al., 2025) find that integrating the decreasing value of perishable products into supply chain models impact strategic decisions on network design.

In addition to perishability, we also consider the influence of the spatial concentration of agricultural production. Agricultural production in Africa also tends to be increasingly spatially concentrated (Dorosh and Wang, 2012; de Bruin et al., 2024), a trend that reflects rising incomes and changing food preferences among a growing urban population (Thériault et al., 2024). Agricultural products which are cultivated intensively may be more spatially concentrated than extensively produced commodities. Intensive production requires greater capital and labor per unit area, and transport costs rise with distance from market, so that intensity declines as distance increases (Han et al., 2022). This theory the comparative advantage of intensive versus extensive production when taking into account distance from markets and transportation costs was first articulated by in geography by Von Thünen (Fischer, 2011).

In our conceptual framework, perishability shapes trade networks by constraining the distance a crop can travel before it spoils. A highly perishable crop must move more quickly and over shorter distances, which limits the number of potential trading partners and reduces the overall connectivity of the network. The intensity of production relates to how much of a commodity is produced per unit of land, which shapes trade networks by centralizing flows. Where production is highly intensive and spatially concentrated, large volumes of a crop flow outward from a small number of highly productive nodes, creating networks that are more centralized. These two dimensions allow for crop networks to be positioned and compared, as on Figure 1.

Figure 1. Perishability, concentration of production and trade network structure

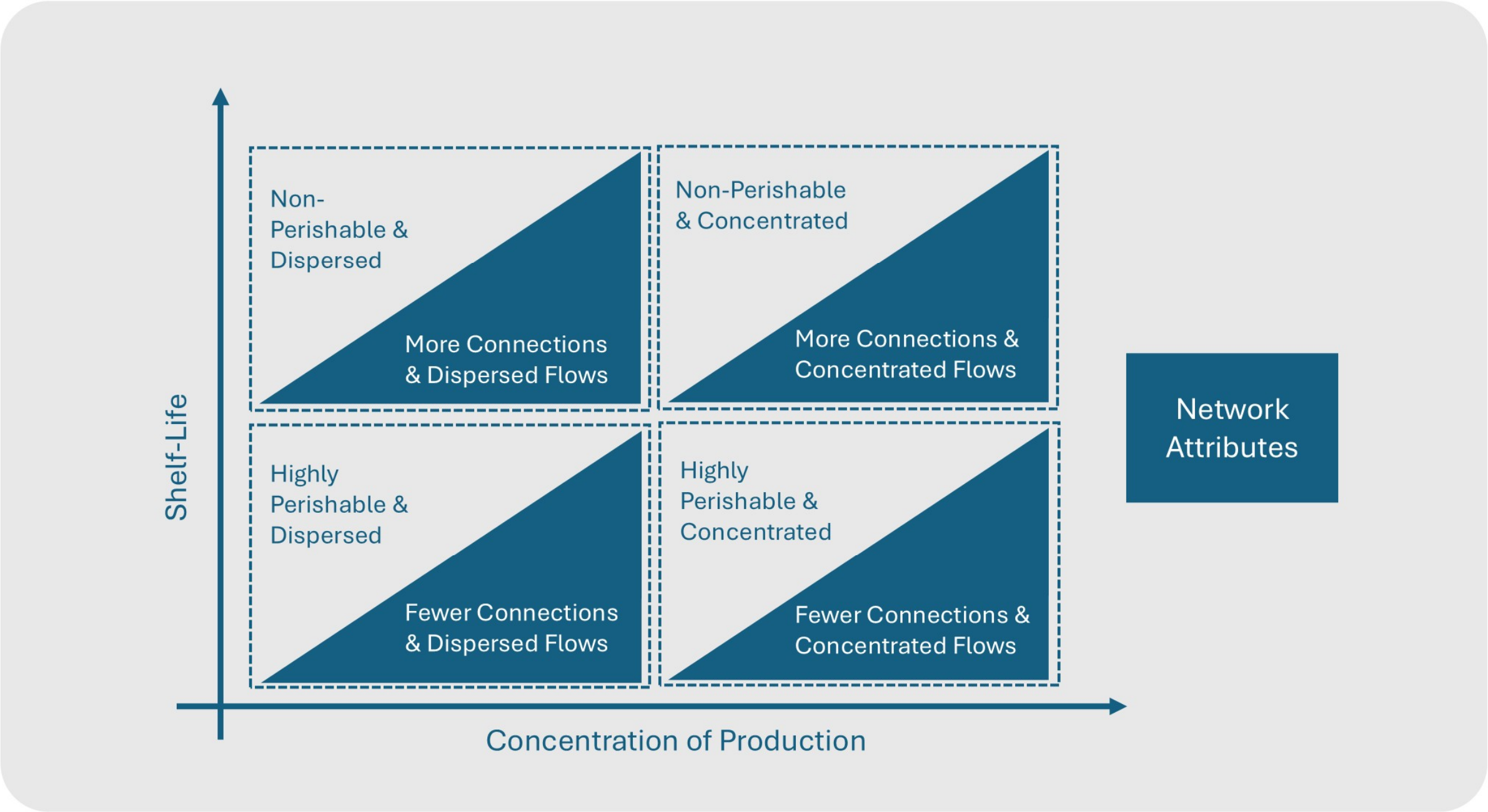

Source: authors. Note: this conceptual diagram shows the different crop categories based on perishability and the concentration of production. To make the y-axis more intuitive we map crops based on increasing shelf-life, which is the same as decreasing perishability.

This framework generates testable predictions about how crop networks should differ from one another and also how they might change over time in response to changes in production or transport. For example, the introduction of cold storage for a perishable crop reduces its perishability and increases network connectivity by enabling longer distance trade. However, cold storage infrastructure tends to be capital-intensive and spatially concentrated which would intensify production in locations with accessible cold storage and increasing the network centralization. A crop network with cold storage should therefore be both more connected and more centralized than the same crop network without cold storage.

## 4. Data and methods

### *4.1 Trade data*

The data used in our study were collected by CILSS and regional partner organizations in West Africa. With more than 300,000 observations across 168 agricultural products collected since 2009, the CILSS dataset is unique in terms of its cross-border regional coverage and capture of both formal and informal agricultural trade (Bouët et al., 2021; OECD, 2025a). CILSS data is collected using standardized data collection forms administered by trained enumerators at key markets called collection points (Bouët et al., 2017; Valerio et al., 2020). Data is collected daily for the volume, value, origin and destination points of trade along the main corridors in the region (Mitaritonna and Traoré, 2017). However, CILSS data collection is more concentrated among the markets in the central trade corridor of the region (Valerio et al., 2020).

The CILSS trade data cover dozens of crops with very different tonnage and spatial coverage. Because our objective is to characterize and analyze the regional geography of agricultural networks, we focus on five crops that are widely produced across West Africa and for which a significant number of observations have been recorded from 2010 to 2022: maize, millet, onion, rice and tomato. In some cases, multiple product codes were used for the same crop. Where necessary, we combined the different codes used by CILSS into five crop categories, resulting in 93,226 observations (see Table 1A in the Appendix).

Each of the trade movement observations in the CILSS dataset consists of an origin point, collection point and destination point. To create a network based on origin-destination pairs, we reformatted the data to separate the origin to collection point movements, and collection point to destination movements, thus doubling the number of movements (see Table 2A in the Appendix). However, some observations were incomplete, some had unusable market names (e.g. name of a country – 19,067 observations), some indicated a self-loop (e.g. the origin and destination point were the same), and some markets could not be geolocated; all of these records were removed from the dataset (Table 1). After cleaning the data, our dataset consists of more than 62,000 observations: maize is the most represented with 34,996 observations followed by onion (12,959), millet (6,208), tomato (4,156) and rice (3,705). Onion kept the highest percentage of observations after cleaning with more than half of the data, followed by maize (39%), millet (24%), and rice and tomato (17% each).

Table 1. Data cleaning of CILSS trade data

| Crop | Number of observations pre-data cleaning | Number of observations after market cleaning | Number of observations after self-loops removed | Percent of observations remaining after cleaning |
| --- | --- | --- | --- | --- |
| Maize | 90,438 | 53,591 | 34,996 | 39% |
| Millet | 25,966 | 12,080 | 6,208 | 24% |
| Onion | 23,442 | 17,751 | 12,959 | 55% |
| Rice | 22,506 | 10,483 | 3,705 | 17% |
| Tomato | 24,100 | 9,293 | 4,156 | 17% |
| ***Total*** | ***186,452*** | ***103,198*** | ***62,024*** | ***33%*** |

Source: authors based on CILSS data.

## *4.2 Network properties*

The CILSS dataset is then used to construct a trade network in which nodes are the unique markets represented in the crop-specific trade network, and edges are the unique directed origin–destination market pairs after trade records between the same pair of markets were aggregated. Specifically, for each crop network each raw record corresponded to a triple $(i,j,w_{ij})$ where $i$ and $j$ are origin and destination ids, and $w_{ij}$ is the flow weight corresponding to the quantity moved between $i$ and $j$. All duplicate dyads $(i,j)$ are aggregated by the sum of weights. For each crop, the directed graph $G=(V,E)$ is built.

To characterize the structure of this trade network, we first use several metrics that determine whether the markets of each crop tend to form closely-knit clusters or be loosely connected to each other: network density, average path length, clustering coefficient, and maximum weak component size. Since trade networks are naturally directed, we also measure the average in/out-degree, maximum strong component size, directed assortativity and reciprocity. Networks that have a high density of trade flows, a high clustering coefficient, and a low average path length are dominated by strongly embedded economic ties. On the contrary, networks in which markets have few ties to each other, do not form dense clusters, and are far apart, are characteristic of looser economic exchanges (OECD, 2019).

*Network density* measures the proportion of all possible directed links that were observed, excluding self-loops. *Average degree* measures the mean number of connections a market is connected to for each crop network. The *average path length* measures the average number of links in the shortest path between markets. To avoid treating high trade volume as greater distance, paths were calculated as unweighted link counts. *Clustering coefficient* measures the extent to which markets connected to the same market are also connected to one another. Higher values indicate greater local clustering or triangular closure among markets. The *maximum weak component* is the size of the largest connected component of the network when links are considered as undirected. The *maximum strong component* is the size of the largest connected component of the network when direction of links are considered. *Reciprocity* measures the extent to which trade connections are bidirectional. It is calculated as the proportion of directed links for which a link in the opposite direction also exists. Values closer to 1 indicate that more pairs of markets trade in both directions; values closer to 0 indicate that trade links are predominantly one-way.

To assess how markets of different size were connected to each other, we also calculated *degree assortativity* measures the tendency for markets to connect with other markets of similar degree. It was calculated as directed degree assortativity, which evaluates the association between the degree of markets at either end of a directed trade link. Positive values indicate assortative mixing where markets with high connectivity tend to connect to other high degree markets. Negative values indicate disassortative mixing where highly connected markets tend to link with low degree markets. Positive degree assortativity is associated with scale-free network structures while negative degree assortativity is associated with networks where long-distance links are costly (Barthélemy, 2011).

Finally, we measured the degree of pairwise similarity in the nodes of each crop network using the Jaccard index. The Jaccard index measures how similar two sets are: the size of their intersection divided by the size of their union. For each pair of crops, we compared the sets of markets appearing as nodes in their networks:

$$J(A, B) = \frac{| V_A \cap V_B |}{| V_A \cup V_B |},$$

where $V_A$ and $V_B$ are the sets of markets in the networks for crops $A$ and $B$. The numerator is the number of markets present in both networks, and the denominator is the number present in either network. A value of 0 indicates no shared markets, while 1 indicates identical sets of markets.

### *4.3 Assessing crop perishability and production concentration*

After describing the structure of the trade networks, we turned to the two main dimensions of our analysis, crop perishability and production concentration. We first examined whether crops with greater perishability or input requirements were more likely to be produced near urban markets. For each crop we calculated the percent of production within 5-, 10-, 25-and 50-kilometer buffers of each urban center in the region defined as agglomerations with 10,000 people or more using data on urban areas from Africapolis (OECD/SWAC, 2025). Africapolis builds on a standardized definition of urban agglomerations that can be applied anywhere on the African continent from 1950 to 2020, which makes it ideally suited to our study. We also examined the spatial distribution of trade by calculating the Euclidean distance between the origin and destination market associated with each directed trade record. Distances were calculated from the geographic coordinates of the market locations and expressed in kilometers.

To evaluate how spatially concentrated production was, we used Global Moran’s I for each crop using gridded production estimates from IFPRI Spatial Production Allocation Model (SPAM) 2020 and inverse-distance spatial weights, where nearby grid cells contributed more strongly than distant cells (IFPRI, 2026). Moran’s I is a spatial autocorrelation metrics that compares the observed spatial covariance in production among weighted neighboring cells with that expected under a random spatial distribution (Anselin, 1995). To facilitate comparison across crops, Moran’s I was standardized as a z-score. Positive z-scores indicate positive spatial autocorrelation, meaning that cells with similar production values tend to occur near one another; larger positive z-scores indicate stronger evidence of spatial clustering relative to randomness.

### *4.4 Comparing connectivity and centralization*

Our last step was to determine to what extent the connectivity and centralization of each crop varied. We used three complementary dimensions to evaluate this: *weighted degree centralization* measures the concentration of trade volume among markets, *flow redundancy* measures the structure of trade flows beyond marginal market totals, and *modularity* measures the extent of community segmentation.

*Weighted degree centralization* was used to assess the extent to which trade volume was concentrated among markets. Since the networks are directed, centralization was calculated separately for in-strength, out-strength, and overall strength, capturing the concentration of receiving flows, sending flows, and total flows, respectively. For each market $i$ and each measure, strength $k_i$ was calculated as the sum of trade quantities on the relevant links. The market’s strength was then expressed as a share of network strength for that measure:

$$s_i = \frac{k_i}{\sum_{j=1}^{n} k_j},$$

where $n$ is the number of markets. Weighted degree centralization was calculated by comparing each market’s trade-volume share to that of the most central market:

$$C_S = \frac{\sum_{i=1}^{n}[\max(p) - p_i]}{(n-1)}$$

For in-strength and out-strength the denominator is $n - 1$. The denominator scales to its maximum possible value, allowing comparisons across networks of different sizes. Values near 0 indicate a more even distribution of trade volume. Values near 1 indicate that one market receives nearly all trade volume (in-strength) or sends nearly all trade volume (out-strength).

*Flow redundancy* was calculated from the distribution of weighted directed trade flows among markets. $T_{ij}$ denotes the total trade quantity from origin market $i$ to destination market $j$, $T_{i.}$ the total outflow from origin $i$, $T_{.j}$ the total inflow to destination $j$, and $T_{..}$ the total trade volume in the crop network. This measure captures redundancy or dispersion in the organization of trade flows, rather than simply the number of alternative physical routes between markets. Flow redundancy was calculated using the formula from Kharazzi et al. (2017), which associated higher network resilience with higher flow redundancy:

$$R = -\sum_{i,j} \frac{T_{ij}}{T_{..}} \log\left(\frac{T_{ij}^2}{T_{i.}T_{.j}}\right)$$

*Modularity* was used to quantify the extent to which each crop trade network was organized into relatively distinct communities of markets. Modularity compares the observed number of links within communities to the number expected under a null model that preserves the network’s degree distribution.Following the work of Dugué and Perez (2022) we used the directed Louvain algorithm. Communities were identified using the DirectedLouvainR R package (Adam, 2026). This method performs well on directed networks compared to other directed network algorithms. Modularity compares the observed number of links within communities to the number expected under a null model that preserves the network’s degree distribution.

Higher modularity values indicate that markets have more connections within their assigned communities than would be expected by chance, suggesting stronger segmentation of the trade network into market clusters. Lower values indicate weaker community structure and more diffuse connections across the network.

## 5. Results

First, we describe the subnational structure of the five crop trade networks. Next, we characterize each crop based on its perishability and spatial concentration of production. Finally, we compare the network properties of the crop trade networks to examine our hypothesis that similarities in perishability and the spatial concentration of production can explain patterns in crop network structure.

### *5.1. Geography of crop trade networks in West Africa*

Trade networks have a distinct geography (Figure 2). The maize trade network is the largest of all of the crop networks examined. Because maize is a staple crop grown in rain-fed production systems throughout the region, the majority of connections link east-west rather than north-south. Trade flows are particularly vigorous between Sahelian markets, notably between Baban Mutun and Kankara in northern Nigeria, Banfora and Bobo Dialousso in Burkina Faso, and Diawala and Ouamèlhoro in northern Côte d’Ivoire. The major north-south connections are between western Mali and Abidjan and northern Côte d’Ivoire and Abidjan. Similarly to the maize network, the millet trade network is characterized by strong east-west connections between Katsina and Kano in Nigeria, Dakoro in Niger, Batié and Loumana in Burkina Faso, and Korhogo in northern Côte d’Ivoire. There are relatively few north-south connections and many market clusters near the largest production areas in southern Niger near Maradi and Zinder.

Figure 2. West African agricultural trade networks

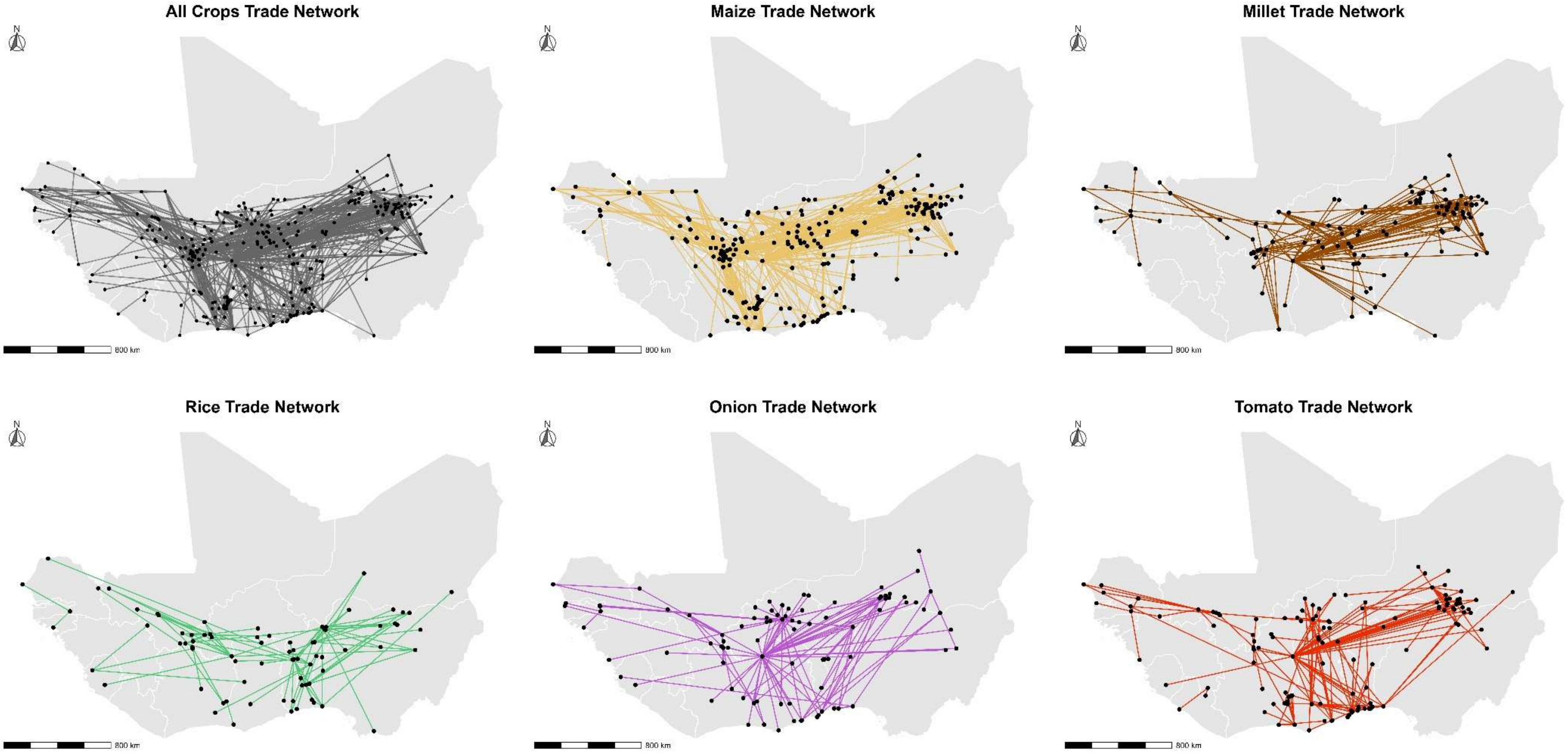

Source: authors based on CILSS data.

The rice network is noticeably sparser than the maize and millet trade networks. Rice supply chains are centered around several major production hubs where irrigation is possible, along floodplains, deltas, and irrigated valleys such as the Senegal and Niger rivers. These production regions supply large urban centers such as Lomé and Lagos, where locally grown rice is primarily consumed. In this network, numerous small production centers are connected to a handful of collection centers, which are themselves connected to a very large consumption center.

The Dendi region, in southern Niger, which borders Benin and Nigeria, is a case in point. Most of the rice of the Dendi is produced by smallholder farmers along the banks of the Niger River (Walther et al., 2019). Nigerian middlemen travel through the countryside to buy the crop before the harvest season. Once harvested, the rice is transported by carts and small trucks to three small border towns (Gaya in Niger, Malanville in Benin, and Kamba in Nigeria) where it is temporarily stored before being exported to the Sokoto market in Nigeria, more than 300 km away. This informal network meets the growing demand of the Nigerian market, despite the fact that Nigeria officially bans all rice imports by land. It involves major traders capable of transporting several thousand tons of rice annually across Nigeria’s national borders, thanks to their connections within Nigerian customs.

The onion trade has a completely different geography compared to the previous crop trade networks. Much of it is sold extremely far away from production areas (more than 1,000 km) by countries such as Niger, whose weather conditions and soils are well adapted to the cultivation of onions. In the Nigerien regions of Madaoua and Konni, several hundred small-scale farmers grow a variety called Violet de Galmi, which is particularly popular among West African consumers because it can be stored for up to six months. Onions are grown during the dry season, from September to December and from December to March, using irrigated farming. Onions produced during the first harvest are immediately sold on the regional market while those from the second harvest are stored locally before being resold when prices rise. These techniques allow Nigerien producers to supply the regional market continuously. As in the rice value chain (OECD, 2019), onion marketing involves numerous intermediaries. Rural collectors buy the produce from farmers. After finding a buyer, they oversee the bagging and loading onto large trucks. Most of Niger’s onions are shipped to Ghana and Côte d’Ivoire, two countries where production falls far short of urban demand (Mallam, 2019).

The structure of the tomato network reflects that, in the absence of refrigerated trucks, tomatoes tend to sold as close as possible to their production areas. In Senegal, for example, fresh tomato is produced in the periphery of Dakar and Zinguichor, while much of the tomato consumed in Abidjan and Yamoussoukro comes from the Bouaké area in Central Côte d’Ivoire. Although tomatoes are perishable, growing demand from the Gulf of Guinea has spurred trade over longer distances, particularly between southern Burkina Faso and Ghana, and between southern Mali and Côte d’Ivoire, which emerges as the most significant cross-border trade route in our analysis. Tomato exports from the Sahel to the Gulf of Guinea are particularly significant during the first half of the year (lean season), during which production in the south cannot meet local demand (OECD, 2025a).

Looking across all crops, we can compare the percentage of shared markets between them using the Jaccard index (Figure 3). Maize and millet had the highest degree of shared markets (0.44), followed by tomato and onion (0.32) and maize/millet and tomato (0.30). The rice trade network had relatively small market overlap compared to all other crops (0.23 to 0.20).

Figure 3. Pairwise Node Overlap Between Crop Networks

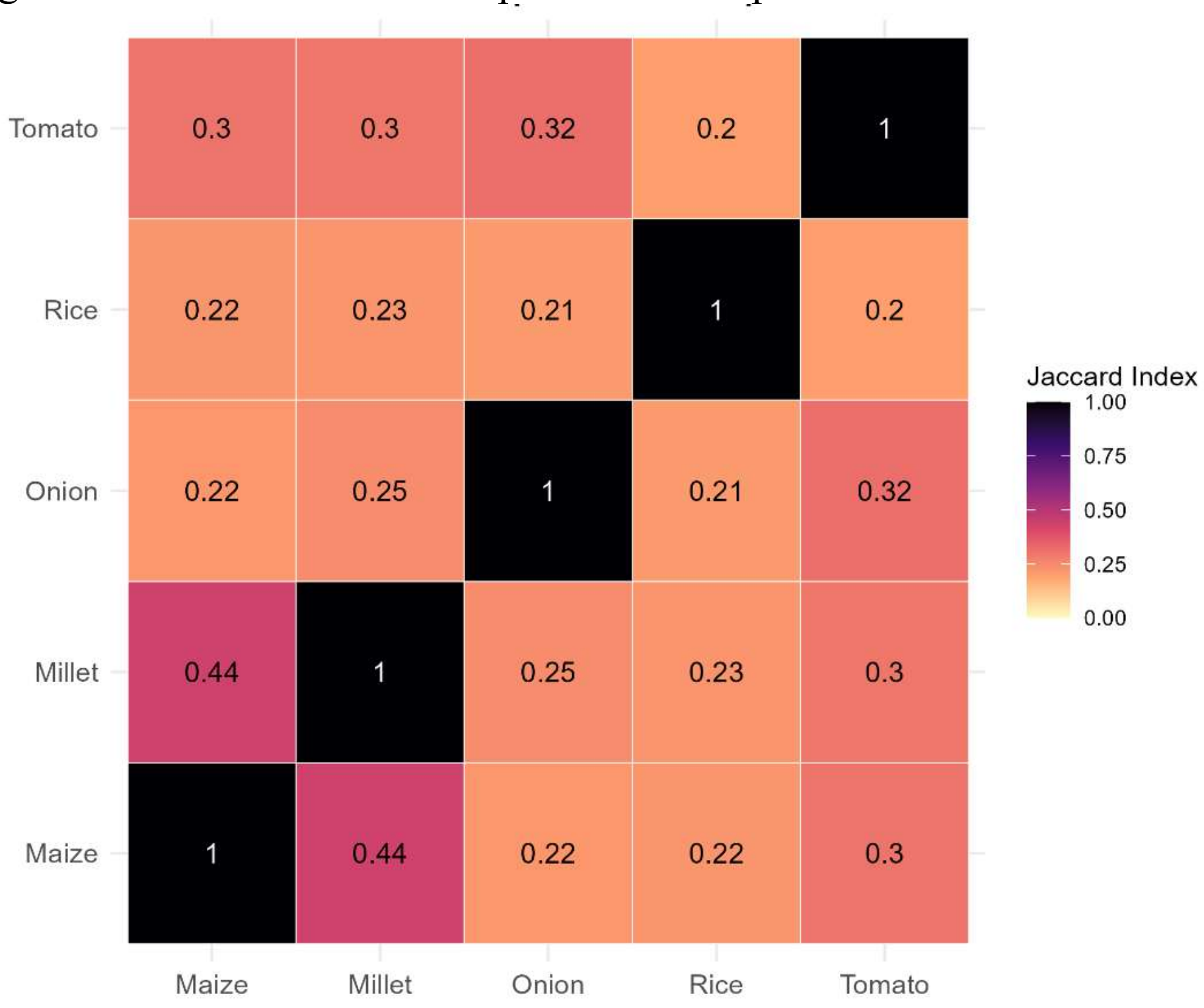

Source: authors based on CILSS data.

The amount of trade observed regionally is strongly associated with the Euclidian distance between markets (Figure 4). Maize and millet experience a steep distance decay followed by a secondary peak at longer distances. Our analysis suggests that 49% of maize and 55% of millet are sold within 500 km. These crops are cultivated everywhere across the Sahel and the Sudanese region respectively and there is little incentive for traders to export maize and millet over more than 1,000 km. The only portion of the production that is exported over longer distances (1,500 km) supplies major coastal urban centers, such as Cotonou, Lomé and Abidjan, where a Sahelian diaspora that consumes millet and corn has settled (Koné, 2015).

In contrast to maize and millet, onion shows a high frequency of volume of trade between 1,000 and 1,500 km. Our results show that 65% of onion is sold more than 1,000 km away from the origin market. This is principally due to the fact that regional onion production is highly specialized in certain areas, such as southern Niger, which are then able to export the crop over long distances. While rice production is also specialized, the vast majority of rice trade links observed with 85% of the trade volume sold within 500 km of the origin market. Similarly, 87% of the tomato trade volume was within 500 km of the origin market.

Figure 4. Trade volume versus market distance by crop

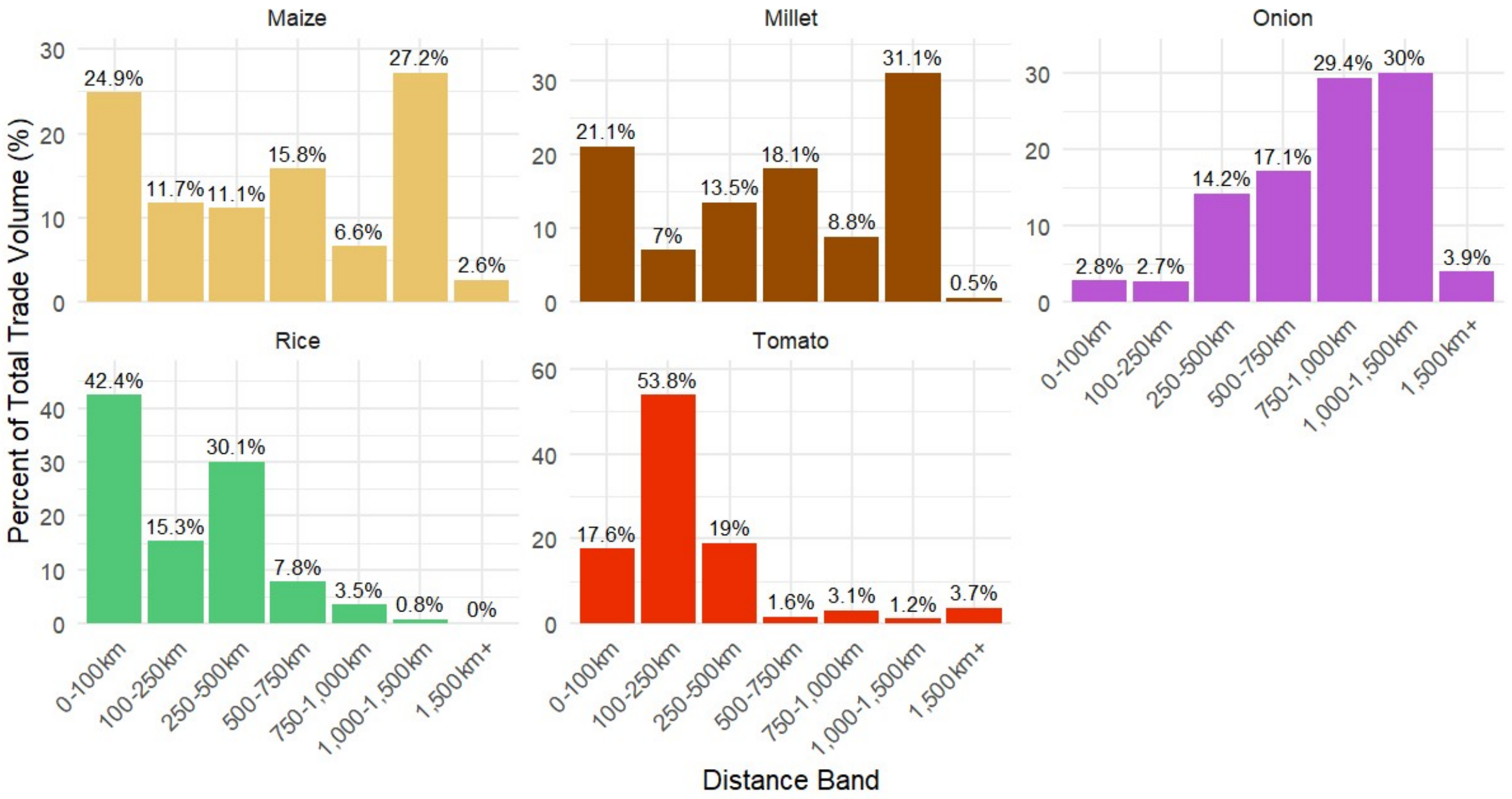

Source: authors based on CILSS data.

### *5.3 Crop trade network properties*

Trade networks tend to have a rather loose structure which reflects their regional, rather than local, scale (Table 2). Across all crops, the trade networks were sparse, with densities ranging from 0.009 for maize to 0.017 for rice. Maize formed the largest network, containing 237 markets, 486 directed links, and 34,996 retained trade observations; it also had the largest weakly connected component (232 markets). The other networks were smaller, ranging from 80 nodes for rice to 124 nodes for tomato. The maize trade network has the highest average degree (2.05), followed by millet and onion (1.44 and 1.41 respectively), with rice and tomato having the lowest average degree with 1.35 and 1.33 respectively. Average path lengths were broadly similar across maize, millet, onion, and rice, ranging from 3.2 to 3.9 steps between markets within each network’s largest weak component. Tomato was the exception, with the highest average path length (4.39), suggesting that markets in its main connected component were on average further apart in terms of network distance. Maize had the largest weak component as well as strong component size, while rice had the smallest weak and strong component sizes. The millet and onion trade networks had the highest degree of reciprocity (0.24 and 0.23 respectively), while the rice network had the lowest reciprocity (0.11).

The directed degree assortativity was negative for maize, millet, onion, and tomato, indicating that highly connected markets tended to link with less-connected markets. This is hardly surprising in a supply chain network in which rural collection points are usually connected to intermediary markets, who serve as storage places before crops are sold on larger urban markets. Onion showed the most negative assortativity (-0.420), followed by tomato (-0.371), maize (-0.316), and millet (-0.302). Rice was the exception, with modest positive assortativity (0.101), meaning that markets had a slight tendency to connect with other markets having a similar degree.

Table 2. Key metrics for each crop network

| Network Property | Maize | Millet | Rice | Tomato | Onion |
| --- | --- | --- | --- | --- | --- |
| Number of nodes | 237 | 121 | 80 | 124 | 92 |
| Number of edges | 486 | 175 | 108 | 165 | 130 |
| Density | 0.0087 | 0.0121 | 0.0171 | 0.0108 | 0.0155 |
| Average degree | 2.0506 | 1.4463 | 1.35 | 1.3306 | 1.413 |
| Average path length | 3.7621 | 3.6708 | 3.862 | 4.3871 | 3.1839 |
| Average clustering coefficient | 0.0873 | 0.0352 | 0.1269 | 0.0343 | 0.0585 |
| Maximum weak component size | 232 | 101 | 66 | 113 | 82 |
| Maximum strong component size | 64 | 28 | 4 | 17 | 18 |
| Reciprocity | 0.1605 | 0.24 | 0.1111 | 0.1333 | 0.2308 |
| Directed assortativity | -0.3159 | -0.3024 | 0.1014 | -0.3707 | -0.4199 |

Source: authors based on CILSS data.

### *5.4 Crop perishability and spatial concentration of production*

In this section, we analyze to what extent perishability and spatial concentration of production contribute to explain differences in the structures of trade network. Using data for each crop from IFPRI SPAM 2020 (IFPRI, 2026), we mapped the production for each crop across the region (Figure 5).

Figure 5. Crop production in West Africa

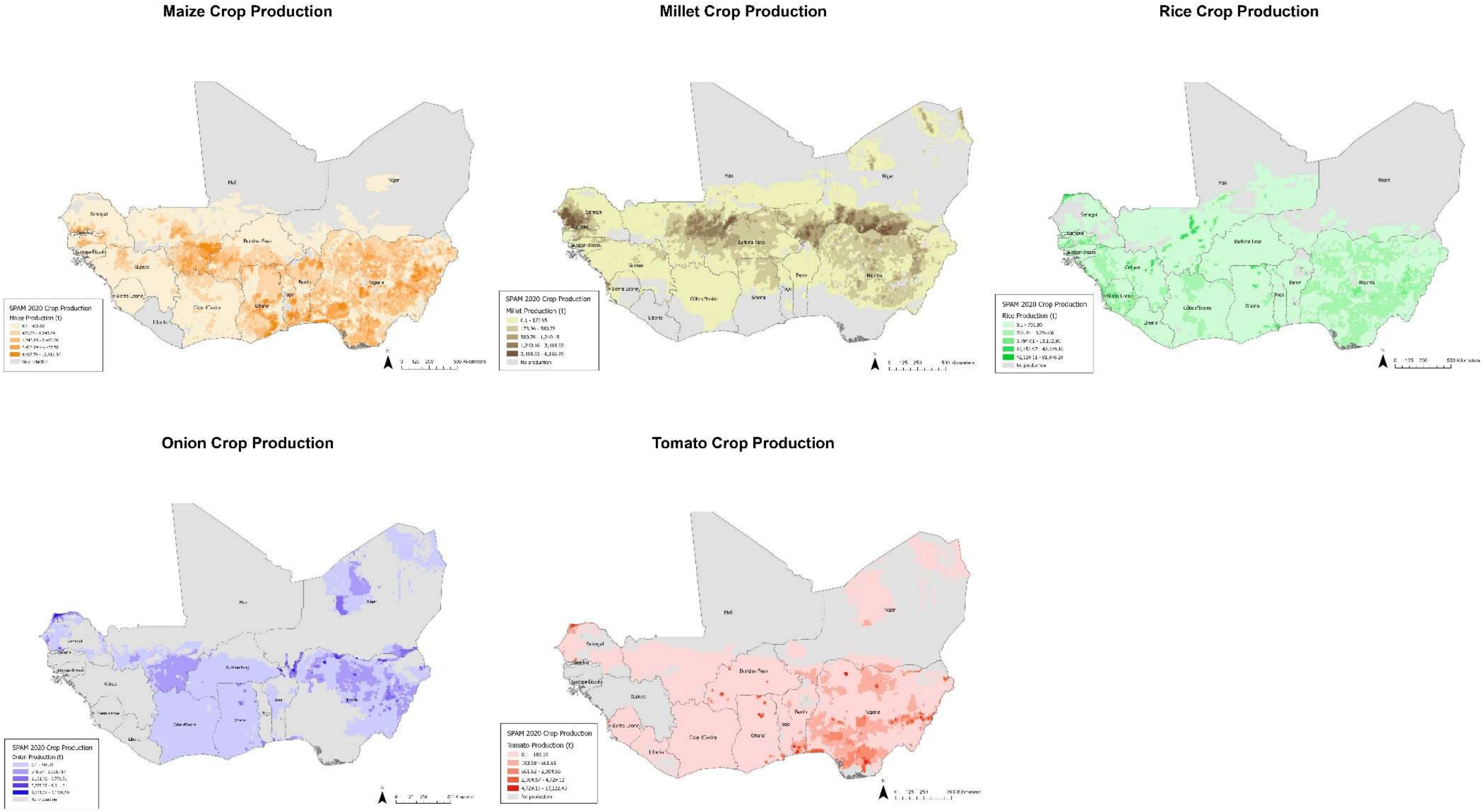

Source: authors calculations based on SPAM 2020 data (IFPRI, 2026).

We then calculated how much of the production was located near urban agglomerations as defined by the OECD’s Africapolis (OECD/SWAC, 2025). Products which require more inputs for production (e.g. pesticides and fertilizers) as well as crops that are highly perishable are more likely to be produced closer to markets. This reduces transport costs for the product as well as for potential inputs for production. Our findings indicate that the most perishable crop, tomato, has the highest percentage of production near urban areas (Figure 6). More than 50% of tomato production is within 10 km of an urban area. In contrast, a low-input crop such as millet only has 20% of production within 10 km of an urban area. Maize, onion, and rice, which are often produced with inputs such as fertilizer, pesticides and irrigation fell in the middle of these two extremes with just over a third of production occurring within 10 km of an urban area.

Figure 6. Production near urban areas by crop

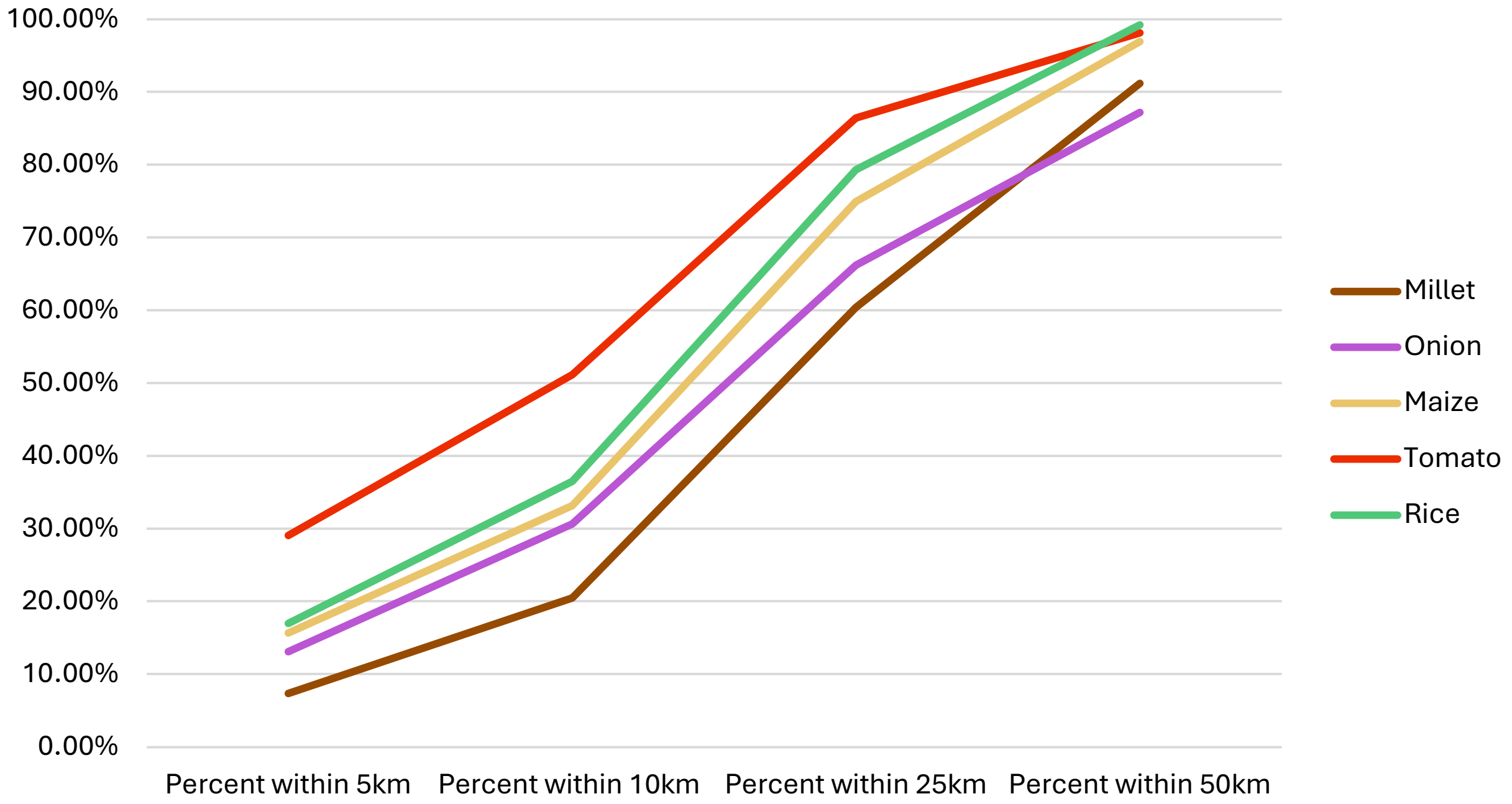

Source: authors calculations based on SPAM 2020 data and Africapolis data for urban agglomerations (OECD/SWAC, 2025; IFPRI, 2026).

We then analyzed to what extent the production of each crop was spatially concentrated using the Moran’s I using inverse weighted distance (Table 3). We find that millet and maize are the crops with the highest levels of spatial clustering while onion and rice are the crops with the lowest levels of clustering. These findings indicate that high production cells are more likely to be near other high production cells in the millet and maize crop maps, thus creating larger clusters of high production. We hypothesized that crops requiring higher inputs for their production such as rice and onion would have their production concentrated in smaller physical areas of production, which is consistent with the results of lower z-scores for those crops. For crops such as rice and onion, grid cells of high production were more likely to be surrounded by grid cells of low production, confining intense production to a smaller physical area. However, tomato production was less concentrated than expected, due to large clusters of production in southern Nigeria, but still closer to onion than to maize.

Based on the results for each crop related to perishability and spatial concentration of production, we categorize the crops along our axes with tomato as highly perishable and moderately concentrated spatially in production (lower right), maize and millet as non-perishable and not concentrated spatially (upper left), and rice and onion as non-perishable and spatially concentrated (upper right) (see Figure 7). None of the crops fit the final category of perishable and spatially concentrated in production (lower left).

Table 3. Moran’s I Z-scores by crop

| Cluster size | Crop | Moran’s I z-score |
| --- | --- | --- |
| Largest clusters | Millet | 308.03 |
| | Maize | 297.24 |
| | Tomato | 252.48 |
| | Onion | 221.01 |
| Smallest clusters | Rice | 198.31 |

Source: authors calculations based on SPAM 2020 data (IFPRI, 2026).

Figure 7. Categorization of crops into the conceptual framework

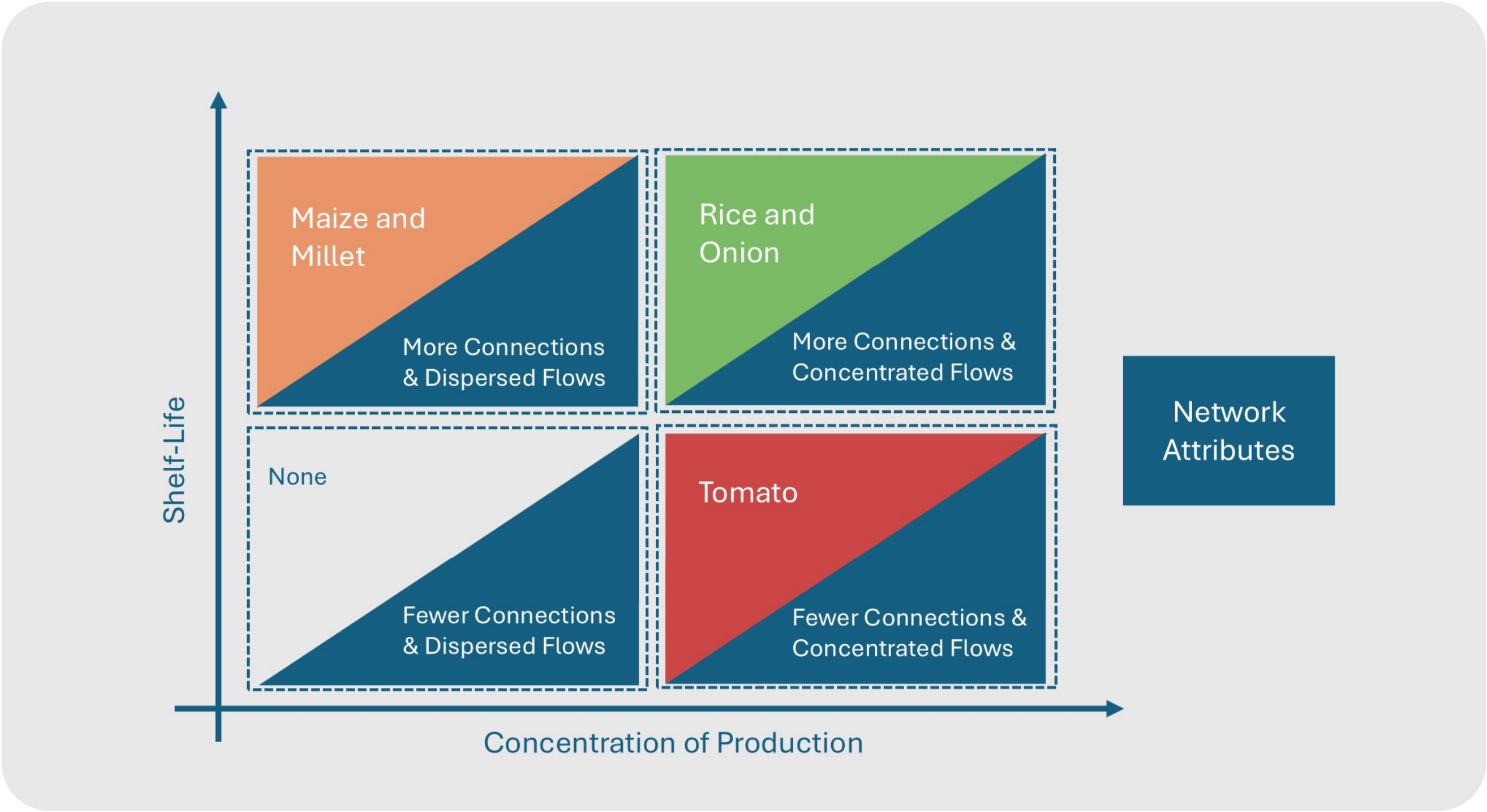

Source: authors.

### *5.5. Network structure – centralization, flow redundancy and modularity*

The last step of our analysis was to examine how crops differ in connectivity and centralization. This was achieved by characterizing crop trade networks along three complementary dimensions: the concentration of trade volume among markets (weighted in/out-degree centralization), the structure of trade flows (flow redundancy), and the extent of community segmentation (directed modularity).

Together, these measures identify three network profiles: onion tends to have a centralized, weakly modular network; maize and millet both have a relatively decentralized and flow-redundant network; and rice and tomato have a modular but less flow-redundant network (Figure 8).

Onion forms a distinct, highly centralized network based on large importers as shown by the high value of in-strength centralization. However, the onion network is also characterized by low modularity and relatively high flow redundancy. This pattern suggests that onion trade is organized around a comparatively concentrated set of high-volume markets, rather than around strongly separated market communities. This is consistent with the literature, which notes that onion is produced in large quantities in a small number of highly specialized regions, from which it is exported across the entire region (Mallam, 2019).

Figure 8. Weighted degree centralization, modularity and flow redundancy results

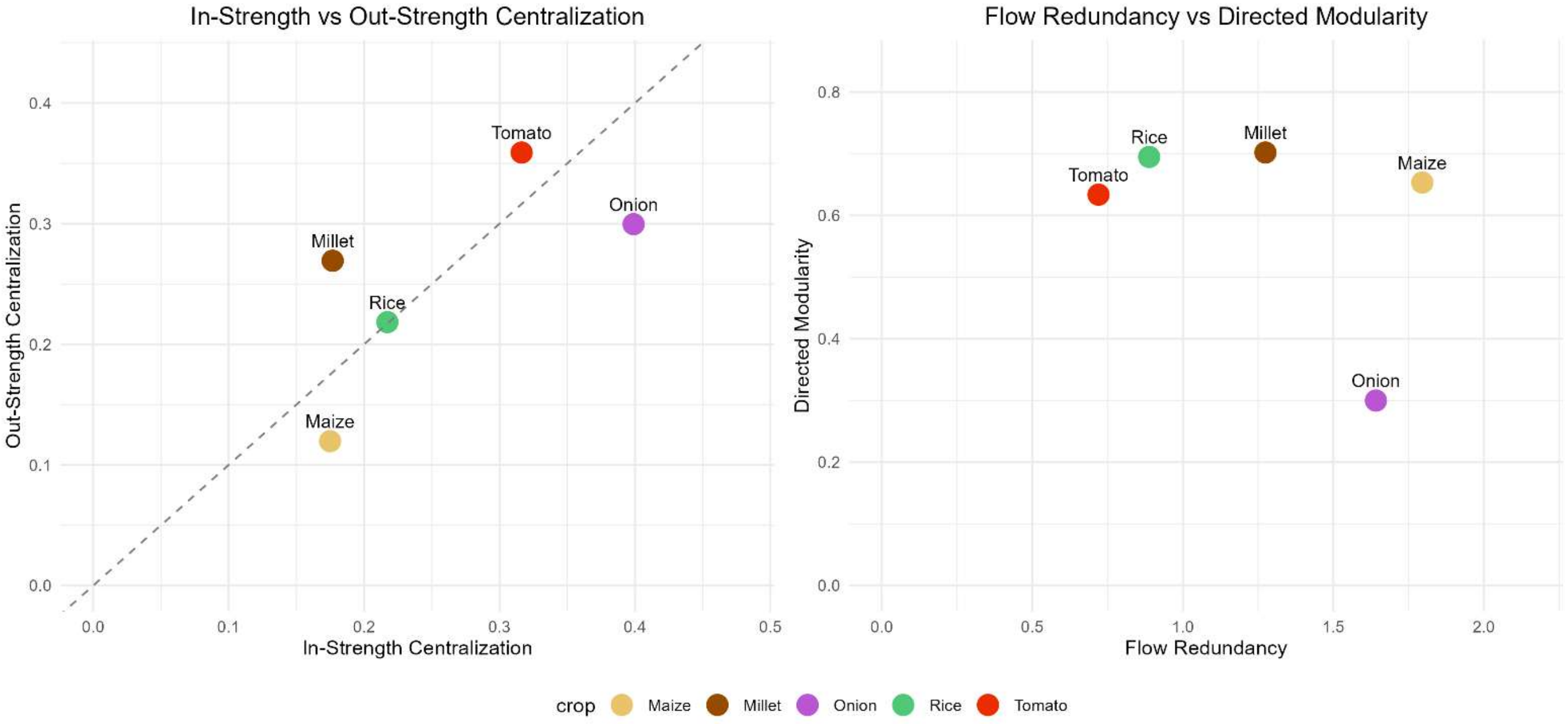

Source: authors based on CILSS data.

This trade structure is significantly different from the one of maize and millet, which are both characterized by relatively low weighted degree centralization, high modularity, and high-to-moderate flow redundancy. Their trade volumes are less concentrated in a small set of dominant markets, while their networks exhibit clearer community structure. This particular structure is associated with crops that can be produced by most farmers, in a wide range of regions that receive at least 350 mm (millet) or 500 mm (maize) of annual rainfall.

Maize has the highest flow redundancy, meaning that flows are more evenly distributed across origin-destination pairs of markets, while millet shows the same general profile with more moderate redundancy. Rice and tomato form a third group with intermediate weighted centralization, relatively high modularity, and the lowest flow redundancy values. Although these networks are also strongly structured into communities, their trade flows appear less redundant than those of maize and millet. Tomato is less modular than rice, but their locations remain close.

These results support our hypothesis that the production and transport characteristics of each crop shape its network structure. The patterns observed in the network properties appear to follow aspects of their economic geography rather than crop type. However, contrary to our prediction, the rice network was more similar to the tomato network than the onion network for modularity and flow redundancy. The fact that both rice and tomatoes are consumed primarily in urban centers could explain this peculiarity. Rice is also a crop with many segmented markets and the target of import-export policies which may influence its structure compared with other crops (del Villar and Lançon, 2015; Obayelu et al., 2025).

In our conceptual framework, we did not consider the influence of modularity on network structure independent of connectivity to perishability. However, both rice and tomato networks display relatively short average distances for trade and high modularity, pointing towards the importance of local community structures for those networks likely centered around urban consumption areas where tomato is mainly produced and rice is a preferred cereal. Further research could explore the different network structures for rice depending on the type.

## 6. Conclusion

This study had the dual objectives of describing the structure of agricultural networks in West Africa and identifying certain factors that might explain the distinctive structure of the region’s major crops. To this end, we hypothesized that the structure of agricultural networks would be particularly influenced by the crops’ ability to be transported over long distances without spoiling and by the spatial distribution of their production.

Our hypothesis that the perishability and production patterns of agricultural products should give rise to different types of networks has been largely confirmed. Products that are not very perishable and are produced in a dispersed manner across the region, such as maize and millet, exhibit a similar structure, characterized by higher redundancy and modularity, and low centralization. Conversely, products that are highly perishable such as tomatoes, are distinguished by high centralization and modularity with low flow redundancy. Finally, products that can be transported without spoiling and are produced in highly concentrated areas, such as onions, have high centralization and flow redundancy, but low modularity. These findings demonstrate how underlying characteristics of a crop and its production can influence trade network structure.

The differences in network centralization, flow redundancy and modularity have direct implications for the potential resilience of these networks (Kharrazi et al., 2017; Torreggiani et al., 2018; Li et al., 2024). Generally speaking, centralized networks are potentially more vulnerable to shocks such as droughts and political crises that could affect their key nodes, than decentralized networks relying on alternative routes between production areas. Modularity can increase network resilience by allowing for shocks to be buffered and contained within communities rather than spreading throughout the network (Kharrazi et al., 2020). Thus far, however, the peculiar structure of various crop trade networks is rarely considered in the policies implemented to support food security in the region. Our paper makes a key contribution to this debate by showing that the *scale* of these agricultural networks extends far beyond national borders. Onions from eastern Niger cross several borders to supply the major urban markets of the Gulf of Guinea, more than 1,700 km away. Even grains, which are produced in abundance from Senegal to Chad, are the subject of large-scale regional trade, the importance of which for food security has often been underestimated in favor of export crops (OECD, 2025a). In other words, our article emphasizes that, in a region divided into some fifteen countries, the appropriate scale for addressing food security is necessarily regional.

It follows that agricultural policies should also be harmonized at the regional level, considering the specific characteristics of each product. Unfortunately, this is not the case in West Africa, with a focus on a model of food self-sufficiency limited to national borders, which manifests in policies such as border closures and import bans. These measures not only run counter to the states’ commitments to regional organizations, such as the Economic Community of West African States (ECOWAS) or the West African Economic and Monetary Union (WAEMU), but also to the very logic of trade networks that we have documented in this paper.

Our paper shows in this regard that the routes taken by the main agricultural products are highly diverse: some follow the north-south corridors linking the Sahel to the Gulf of Guinea, but others, such as the maize and millet, run from east to west or cut across the region. The infrastructure supporting these economic exchanges is largely inadequate in the current context: road density remains very low, while road maintenance remains precarious (OECD, 2025b). The regional dimension is not limited to trade; it also concerns production, which is frequently cross-border. West African states often share watersheds or rivers that are prime areas for agricultural production, such as in the Dendi region, where local rice is produced across Niger, Benin, and Nigeria along the Niger River. There is currently no coordinated policy governing the networks that market these products.

The implementation of any regional agricultural policies requires that states move beyond the “corridor” approach that currently characterizes initiatives aimed at promoting regional integration (Byiers, 2026). Our article, on the contrary, demonstrates the value of adopting policies based on a more relational approach to the production and commercialization of agricultural products. This network-based approach offers several advantages over the current corridor-based approach. Transportation corridors are designed with an extractive logic, aimed primarily at connecting sources of raw materials to maritime markets (Lamarque and Nugent, 2022). Unlike the networks we have examined in this paper, corridors aim to move resources in high demand on the global market as quickly and efficiently as possible, that is, with as little delay and corruption as possible. These corridors primarily benefit large, formal businesses at the expense of local entrepreneurs (Dobler, 2016).

Our findings suggest that trade policies should support the actors, places, and infrastructure that contributes to regional integration on a day-to-day basis, such as local traders, markets of all sizes which form the nodes of trade networks, and road conditions outside of the proposed corridors. Rather than creating a tunnel effect along trade corridors, these agricultural policies would aim to promote the local economic development that arises along value chains. Such policies would be particularly well-suited to addressing the many uncertainties affecting regional trade by enhancing network connectivity and thus resilience. A trade network is, in fact, more flexible and resilient than a single corridor. It can adapt to new consumer demands or shocks due to political or climate crises, such as the recent split of Alliance of Sahel States (AES) from ECOWAS.

**Acknowledgements**
Thank you to Andrea Apolloni and Alban Mas Aparisi for their helpful comments.

# 8. Appendix

Table 1A. CILSS product codes

| Crop | Product Code | Raw Observations |
| --- | --- | --- |
| Maize | Maize White | 28,615 |
| Maize | Maize Yellow | 16,401 |
| Maize | Maize Maize | 203 |
| Maize Total | | 45,219 |
| Millet | Millet Gray | 8,077 |
| Millet | Millet Black | 3,942 |
| Millet | Millet White | 800 |
| Millet | Millet Red | 164 |
| Millet Total | | 12,983 |
| Onion | Onion Onion | 6,531 |
| Onion | Onion Fresh | 3,360 |
| Onion | Onion Red | 1,830 |
| Onion Total | | 11,721 |
| Rice | Rice Parboiled | 9,567 |
| Rice | Rice Paddy | 1,161 |
| Rice | Rice White rice | 301 |
| Rice | Rice Rice | 224 |
| Rice Total | | 11,253 |
| Tomato | Tomato Fresh Tomato | 12,050 |
| Tomato Total | | 12,050 |

Table 2A. Reformatting of crop trade observations

| Crop | Observations after product codes combined | Observations after data reformatted (2x raw data) |
| --- | --- | --- |
| Maize | 45,219 | 90,438 |
| Millet | 12,983 | 25,966 |
| Onion | 11,721 | 23,442 |
| Rice | 11,253 | 22,506 |
| Tomato | 12,050 | 24,100 |
| ***Total*** | ***93,226*** | ***186,452*** |